\pdfoutput=1
\documentclass[letterpaper]{article} %
\usepackage[preprint]{aaai2027}
\copyrighttext{Accepted at the 41st Annual AAAI Conference on Artificial Intelligence (AAAI-27).}
\usepackage[hyphens]{url}  %
\usepackage{graphicx} %
\usepackage{natbib}  %
\usepackage{caption} %
\usepackage{amsmath,amssymb,amsthm,mathtools}
\usepackage{booktabs}
\usepackage{multirow}
\usepackage{xcolor}
\usepackage{tikz}
\usetikzlibrary{calc,arrows.meta,positioning}
\usepackage{algorithm}
\usepackage{algorithmic}
\graphicspath{{figures/}}

\newtheorem{theorem}{Theorem}
\newtheorem{lemma}{Lemma}
\newtheorem{proposition}{Proposition}

\theoremstyle{definition}
\newtheorem{definition}{Definition}

\newcommand{\PZ}{\mathcal{P}\mathcal{Z}}

\newcommand{\R}{\mathbb{R}}
\newcommand{\N}{\mathbb{N}}
\newcommand{\GI}{G_I}
\newcommand{\diag}{\operatorname{diag}}
\newcommand{\boxhull}{\operatorname{box}}

\newcommand{\vol}{\operatorname{vol}}
\newcommand{\WM}{\textsc{WrapMin}}
\newcommand{\one}{\mathbf{1}}
\definecolor{cstd}{RGB}{110,110,110}
\definecolor{cnw}{RGB}{200,40,40}
\definecolor{cwm}{RGB}{26,140,60}
\newcommand{\good}[1]{#1}
\newcommand{\bad}[1]{#1}

\title{\textsc{WrapMin}: Adaptive Order Reduction for Neural-Network Verification}

\author{
    Peng Xie\textsuperscript{\rm 1},
    Yanliang Huang\textsuperscript{\rm 1},
    Zhen Zhang\textsuperscript{\rm 1},
    Sriram Sankaranarayanan\textsuperscript{\rm 2},
    Amr Alanwar\textsuperscript{\rm 1}
}
\affiliations{
    \textsuperscript{\rm 1}Department of Computer Engineering, TUM School of Computation, Information and Technology,\\
    Technical University of Munich, Heilbronn, Germany\\
    \textsuperscript{\rm 2}Department of Computer Science, University of Colorado Boulder, Boulder, CO, USA\\
    p.xie@tum.de, yanliang.huang@tum.de, zhenzhang.zhang@tum.de, srirams@colorado.edu, alanwar@tum.de
}
\date{}

\begin{document}
\maketitle

\begin{abstract}
Reachability with polynomial zonotopes gives tight, non-convex enclosures of
neural-network outputs, but the representation must be periodically simplified by
\emph{order reduction}, which encloses the discarded generators in an axis-aligned
box---a wrapping step that loses their dependency structure and is the dominant
source of over-approximation. For \emph{Taylor models}, the classical cure for
wrapping is \emph{preconditioning}: carry the computation in a rotated coordinate
frame in which the enclosing box is small. This paper transfers that idea to
polynomial-zonotope order reduction, where the frame of the residual box is a
\emph{free}, sound, budget-preserving degree of freedom. A fixed preconditioning
frame read off the next layer is tight one layer ahead but fragile: it ignores
activation curvature and \emph{compounds} with depth, turning a verifiable deep
network into an unverifiable one. Our method, \WM{}, therefore preconditions
\emph{adaptively}: at each reduction it evaluates a small set of candidate
frames---always including the identity---and keeps the one that \emph{minimizes
the wrapping actually realized after the next layer}, so it is \emph{never worse}
than standard reduction under its objective and stable at depth. Across $40$
random networks \WM{} wins at every tight budget (median output volume
$-57.7\%$), is break-even on the hard $\tanh$ case where the fixed frame is
net-negative, and on a real MNIST network is the
tightest method.
\end{abstract}

\section{Introduction}
\begin{figure*}[t]
\centering
\includegraphics[width=\textwidth]{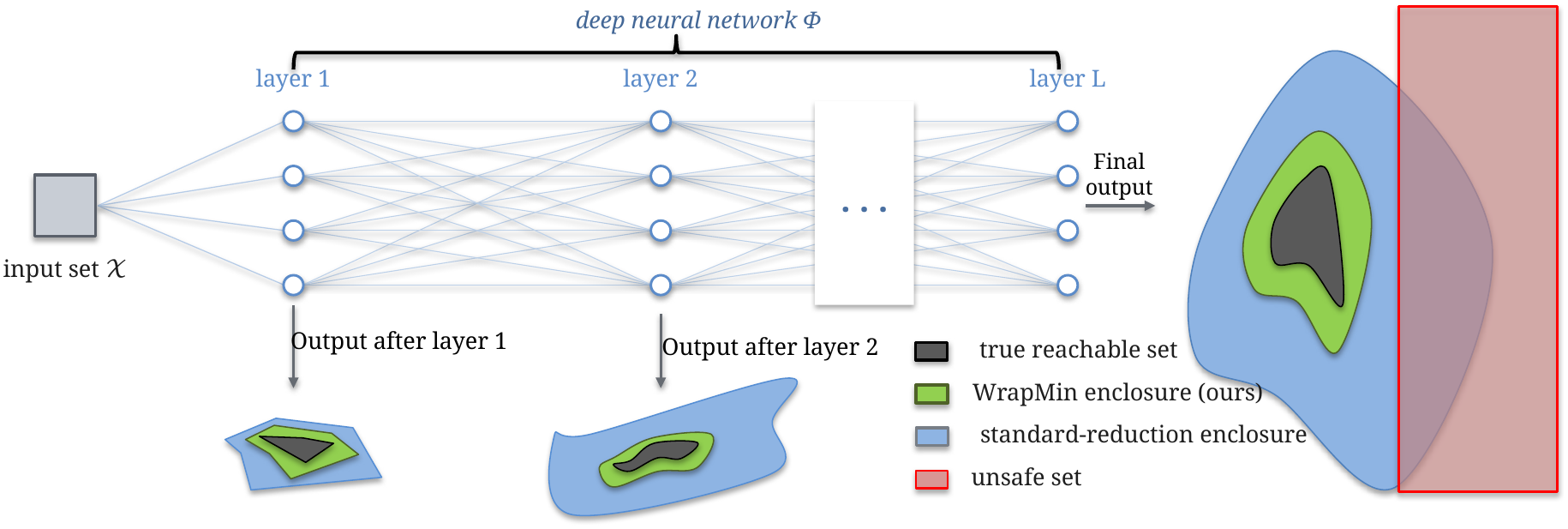}
\caption{\textbf{Order reduction decides the verification verdict.} A set-based
verifier propagates the input set $\mathcal X$ through the deep network $\Phi$,
simplifying (\emph{reducing}) the set after every layer. The \emph{true}
reachable set (gray) is safe: at no depth does it meet the unsafe set (red).
Standard reduction \emph{amplifies the wrapping effect}---the over-approximation
injected at one layer feeds the next---so its enclosure (blue) inflates with
depth until it spuriously intersects the unsafe set, and the safe network is
wrongly reported unsafe. Our fix exploits the \emph{free} orientation of the box
that reduction wraps around the discarded generators, the polynomial-zonotope
analogue of Taylor-model \emph{preconditioning}: \WM{} (green) keeps, at each
reduction, the frame minimizing the wrapping realized after the next layer, so
its enclosure stays tight and the same query is correctly verified.}
\label{fig:teaser}
\end{figure*}
Neural networks are increasingly deployed in safety-critical perception and
control yet remain vulnerable to small input perturbations
\citep{goodfellow2015}, which has motivated extensive work on \emph{formal
verification}: proving that the output of a network stays inside a safe region for
every input in a given set. Testing and adversarial attacks sample only finitely
many of these uncountably many inputs, so they can falsify a property but never
certify it. \emph{Set-based} verification closes this gap: it propagates the entire
input set and returns a sound enclosure of every reachable output, certifying all
perturbations at once. Even for piecewise-linear networks the problem is
NP-hard \citep{katz2017}, and practical verifiers either pose it as an
optimization \citep{xu2020,wang2021} or compute a sound over-approximation of the
output set by reachability analysis \citep{singh2018,gehr2018,kochdumper2023}.

The power of set-based verification therefore stands or falls with the set
representation it propagates: it must stay tight through many nonlinear layers
while remaining efficient. Among set representations for reachability,
\emph{polynomial zonotopes}
\citep{kochdumper2021} are attractive because they enclose nonlinear activations
tightly through polynomial (Taylor-like) abstractions while
supporting an exact and efficient quadratic map
\citep{kochdumper2022}. Verifiers based on them maintain a \emph{single} set and
refine the polynomial order instead of splitting \citep{ladner2023,kochdumper2023},
which is especially valuable in closed-loop settings. The price of tightness is
representation complexity: each nonlinear layer multiplies the number of
generators, so the set must periodically be simplified by \emph{order reduction}.
Standard (Girard) reduction takes the smallest generators, encloses them in an
axis-aligned box, and reintroduces that box as new independent generators. This
step---and only this step---is where dependency structure, and therefore
tightness, is lost. It is the accuracy bottleneck of the whole pipeline:
compounded over depth, its wrapping error alone can flip a verification verdict
from safe to unsafe (Figure~\ref{fig:teaser}).

The same wrapping bottleneck has long been studied for \emph{Taylor models}, where
the standard cure is \emph{preconditioning}: carry the computation in a rotated
coordinate frame chosen so that the remainder box is small
\citep{makino2003,bunger2018}. Verisig\,2.0 adapted exactly this idea to neural
networks, forming a QR frame from the linear part of the normalized Taylor model
\citep{ivanov2021}. Polynomial zonotopes generalize Taylor models
\citep{kochdumper2021}, so the same opportunity is present---and, as we show, the
same pitfalls are too.

\paragraph{The orientation of the residual box is free---but a fixed choice is not enough.}
Girard reduction selects \emph{which} generators to discard by an $\ell_2$
criterion invariant under any orthogonal frame $T$ (Lemma~\ref{lem:invariance}), so
the frame in which the discarded block is boxed is a free, budget-preserving
parameter. The natural fixed choice is the \emph{operator-aligned} frame---$T{=}V$,
the right singular vectors of the next weight $W{=}U\Sigma V^\top$---which provably
tightens the output in every principal direction (Theorem~\ref{thm:main}). But a
fixed, single-layer frame is fragile: blind to the following activation's curvature
(making most $\tanh$ networks \emph{worse} than no preconditioning) and compounding
with depth, on a real $784{\to}200^{6}{\to}10$ sigmoid network it turns a verifiable
query unverifiable (Appendix~\ref{sec:limits}).

\paragraph{\WM{}: minimize the realized wrapping, safely.}
\WM{} instead commits to no frame: at each reduction it evaluates the \emph{actual}
post-layer wrapping of a few candidate frames---the identity, the operator-aligned
frame, and two residual-driven frames---and keeps the minimizer
(Section~\ref{sec:wrapmin}). Because the identity is always a candidate and
reproduces standard reduction, \WM{} is \emph{never worse} than vanilla under its
objective (Proposition~\ref{prop:safe}); minimizing the realized wrapping rather
than a surrogate, it declines to rotate where rotation would hurt, and this
safeguard is exactly what caps the per-layer cost and stops the depth compounding.

\paragraph{Contributions.}
\begin{itemize}\itemsep2pt
\item We frame order-reduction preconditioning for polynomial zonotopes through
  the lens of Taylor-model anti-wrapping, formalize for polynomial zonotopes the
  residual-box orientation freedom long exploited in zonotope order reduction
  \citep{stursberg2003,kopetzki2017,yang2018,althoff2015}
  (Lemma~\ref{lem:invariance}), and give the closed-form
  operator-aligned frame with a per-direction tightness theorem
  (Theorem~\ref{thm:main}).
\item We analyze why a fixed, single-layer frame is fragile---activation curvature
  and depth compounding turn a verifiable deep-network query unverifiable---in
  Appendix~\ref{sec:limits}.
\item We propose \WM{}, an adaptive, safeguarded wrapping-minimizing reduction
  that is sound, budget-preserving, never worse than standard reduction under its
  per-layer objective (Proposition~\ref{prop:safe}), and stable at scale.
\item Across $40$ random networks, an order/scale sweep, and a real
  MNIST-$6{\times}200$ network, \WM{} is the tightest method at every budget,
  is break-even on the hard $\tanh$ case where the fixed frame is net-negative,
  and verifies where standard
  reduction is too loose (Section~\ref{sec:experiments}).
\end{itemize}

\section{Background}\label{sec:background}

Two strands of work meet in our method, and we review each in turn. The first is the
anti-wrapping tradition of Taylor models and validated integration, where
\emph{preconditioning}---carrying the computation in a rotated frame so that an
enclosing box stays small---is the classical cure; it is what motivates treating the
frame of the residual box as a design choice. The second is the
\emph{polynomial-zonotope} representation and its Girard order reduction: the set our
verifier propagates, and the exact step at which that residual box is created.

\subsection{Taylor-model preconditioning and the wrapping effect}
Taylor-model preconditioning is the blueprint for our method: it keeps a
propagated enclosure tight over a long composition of smooth nonlinear
maps---exactly what a neural-network verifier must do across layers.
A Taylor model represents a function on a domain $D\subseteq[-1,1]^n$ as a
polynomial $p$ plus a guaranteed interval remainder $\mathcal I$, so that the true
image lies in $p(D)\oplus\mathcal I$ \citep{makino2003}. Propagating a Taylor
model through a sequence of operations is accurate as long as the remainder stays
small; the classical obstruction is the \emph{wrapping effect}
\citep{moore1966}, where enclosing an
intermediate set by an axis-aligned (or otherwise badly oriented) box repeatedly
inflates the remainder. The standard cure is \emph{preconditioning}: insert an
invertible change of coordinates $T$, carry the computation in the $T$-frame, and
map back, choosing $T$ so the boxed remainder is small. For validated ODE
integration the classical choice is QR preconditioning of the normalized linear
part \citep{lohner1987,makino2003,bunger2018}. Verisig\,2.0 \citep{ivanov2021}
transferred this to neural-network controllers, forming a QR frame from the
dominant \emph{linear} terms of the normalized Taylor model and performing the
layer computation in the refactored representation.
Two lessons carry over to our setting. (i) An orthogonal frame
built from \emph{local linear} information is a strong, cheap default. (ii) The
frame that is good for one step need not be good for the realized multi-step,
nonlinear computation---a tension that, as we will see, becomes acute for order
reduction in deep networks.

\subsection{Polynomial zonotopes}
The verifier needs a set representation that stays tight through many nonlinear
layers without splitting. Polynomial zonotopes are built for exactly this: they
generalize zonotopes, intervals and Taylor models into a single non-convex
representation with an exact affine map and an efficient quadratic map
\citep{kochdumper2021,kochdumper2022}. We use the sparse form.

\begin{definition}[Polynomial zonotope]
Given an offset $c\in\R^{n}$, dependent generators $G\in\R^{n\times h}$,
independent generators $\GI\in\R^{n\times q}$, and an exponent matrix
$E\in\N_0^{p\times h}$, the polynomial zonotope $\PZ=\langle c,G,\GI,E\rangle$ is
\[
\begin{aligned}
\PZ=\Bigl\{\,c
  &+\textstyle\sum_{i=1}^{h}\Bigl(\prod_{k=1}^{p}\alpha_k^{E_{(k,i)}}\Bigr)G_{(\cdot,i)}\\[-1pt]
  &+\textstyle\sum_{j=1}^{q}\beta_j\,G_{I(\cdot,j)}
   \;\Big|\;\alpha_k,\beta_j\in[-1,1]\Bigr\}.
\end{aligned}
\]
\end{definition}
The dependent factors $\alpha_k$ are \emph{shared} across monomials; this shared
dependency is what bends the set. The non-convexity lives entirely in the
dependent part---monomials of total degree $\ge 2$ curve the boundary---whereas the
independent part $\langle 0,\GI\rangle$ is a convex, centrally symmetric zonotope
\citep{girard2005}. For $A\in\R^{m\times n}$, $b\in\R^m$ the affine map is exact,
\begin{equation}\label{eq:affine}
A\,\PZ+b=\langle Ac+b,\;AG,\;A\GI,\;E\rangle,
\end{equation}
and a nonlinear layer with activation $\sigma$ is enclosed by fitting a polynomial
$a_0+a_1x+\dots+a_r x^{r}$ on the input interval of each neuron with a sound remainder
interval $\mathcal I$ (added to $\GI$), and evaluating it through the exact
quadratic map \citep{kochdumper2022}. The quadratic map squares the dependent part
exactly, creating cross-monomials $\alpha_i\alpha_j$, so the number of generators
grows---roughly $O(h^2)$ per order-$2$ layer---and the representation must be
reduced.

\paragraph{Order reduction.}
We reduce with the sensitivity-aware Girard method of CORA
\citep{althoff2015,kochdumper2022}. Let $S$ be the per-dimension sensitivity
weight. The procedure scores every generator (dependent and independent) by the
squared length $\|S\,g\|_2^2$ of its (even-exponent-corrected) column, keeps the
$K$ largest, and collects the discarded columns into the \emph{discarded block}
\begin{equation}\label{eq:M}
M=\bigl[\,G_{\mathrm{rem}}\ \ G_{I,\mathrm{rem}}\,\bigr]\in\R^{n\times m},
\qquad Z_{\mathrm{rem}}=\langle 0,M\rangle .
\end{equation}
We use this $\ell_2$ score throughout ($\ell_1$ and $\ell_\infty$ alternatives
behave almost identically; Appendix~\ref{app:bp}).
It then encloses the discarded zonotope $Z_{\mathrm{rem}}$ by its axis-aligned
interval hull, a box with half-widths
\begin{equation}\label{eq:d}
d_i=\sum_{j=1}^{m}\lvert M_{(i,j)}\rvert=\lVert M_{(i,\cdot)}\rVert_1 ,
\end{equation}
and appends $\diag(d)$ to the independent generators. This box is the \emph{only}
source of over-approximation in reduction, and it is taken in canonical
coordinates. CORA also ships a PCA-\emph{oriented} variant for plain zonotopes
\citep{althoff2015,kopetzki2017}, so the orientation itself is an established
degree of freedom; what has been missing is \emph{which} orientation serves a
deep network, and with what downstream guarantee
(Sections~\ref{sec:free}--\ref{sec:wrapmin}).

\paragraph{Verification.}
A feed-forward network $\Phi$ alternates linear layers $h\mapsto W_k h+b_k$ and
nonlinear layers $h\mapsto\sigma_k(h)$ \citep{kochdumper2023,ladner2023}. Given
an input set $\mathcal X$, the
verifier propagates it through $\Phi$ using \eqref{eq:affine} and the quadratic
map, reducing after each nonlinear layer, and checks the output enclosure
$\mathcal Y\supseteq\Phi(\mathcal X)$ against the specification. For a
classification robustness query with predicted label $\ell$, verification succeeds
iff $\min_{y\in\mathcal Y}\,(y_\ell-y_{c})>0$ for every competing class $c$; a
tighter $\mathcal Y$ yields fewer \texttt{UNKNOWN} answers and less splitting.

\section{The Residual Frame Is Free}\label{sec:free}
When reduction encloses the discarded block in a box, nothing forces that box to
be axis-aligned: one may rotate to any orthogonal frame, box there, and rotate
back---changing neither what is discarded, nor soundness, nor the budget. The
freedom itself is not new---PCA-oriented reduction has long existed for plain
zonotopes and ships in CORA
\citep{stursberg2003,kopetzki2017,yang2018,althoff2015}; this section formalizes
it for polynomial zonotopes and then asks the question that \emph{is} new here:
which frame serves a deep-network verifier. Formally, the
residual box \eqref{eq:d} is axis-aligned only because $Z_{\mathrm{rem}}$ happens
to be boxed in canonical coordinates. Let $T\in O(n)$ be any orthogonal frame. Boxing
$Z_{\mathrm{rem}}$ in the $T$-frame---transform $\widetilde M=T^\top M$, box there
with half-widths $\tilde d_i=\lVert\widetilde M_{(i,\cdot)}\rVert_1$, map back---
produces the (in general non-axis-aligned) residual box
\begin{equation}\label{eq:Bpc}
B_T \;=\; T\,\diag(\tilde d)\,,\qquad
\tilde d_i=\bigl\lVert (T^\top M)_{(i,\cdot)}\bigr\rVert_1 .
\end{equation}
Standard reduction is the special case $T=I$, $B_I=\diag(d)$.

\begin{lemma}[Rotation invariance and soundness]\label{lem:invariance}
For every orthogonal frame $T\in O(n)$: \emph{(i)} the discarded block $M$
\eqref{eq:M} is identical to the one
chosen by standard reduction; \emph{(ii)} the residual box $B_T$ \eqref{eq:Bpc}
contains $Z_{\mathrm{rem}}=\langle 0,M\rangle$, so
reduction remains sound; \emph{(iii)} $B_T$ contributes exactly $n$ independent
generators, so the generator budget is unchanged.
\end{lemma}
\begin{proof}
(i) Generators are scored by Euclidean length and $\|T^\top g\|_2=\|g\|_2$ for
orthogonal $T$; the even-exponent halving and a scalar sensitivity weight act per
column and scale every candidate identically, so the ranking and the discarded
block $M$ are unchanged. (ii) $\boxhull(\cdot)\supseteq(\cdot)$ gives
$B_T=T\,\boxhull(T^\top Z_{\mathrm{rem}})\supseteq Z_{\mathrm{rem}}$. (iii)
$\diag(\tilde d)$ and $\diag(d)$ each have $n$ columns. In the implementation the
keep/discard decision is in any case made once, in canonical coordinates, before
any frame is chosen (Algorithm~\ref{alg:wrapmin}, line~1), so (i) also holds by
construction. (Full proof in
App.~A.1.)
\end{proof}

Lemma~\ref{lem:invariance} says preconditioning changes \emph{nothing} about what
is discarded, about soundness, or about cost---only the \emph{orientation} of the
residual box. The whole question is how to choose $T$; one natural answer minimizes
the volume of the box that reduction \emph{injects}.
\begin{proposition}[Box-bound-minimizing frame]\label{prop:boxvol}
Let $M\in\R^{n\times m}$ be the discarded block \eqref{eq:M}, with $m$ the number
of discarded generators, and let $S=MM^\top\succeq0$ be its Gram matrix. For an
orthogonal frame $T\in O(n)$, let $\langle 0,B_T\rangle$, with $B_T=T\diag(\tilde d)$ and
$\tilde d_i=\lVert(T^\top M)_{(i,\cdot)}\rVert_1$, be the interval hull injected by
reduction in the frame $T$. Then
\begin{equation}\label{eq:boxbound}
\vol\langle 0,B_T\rangle=2^n\!\prod_{i=1}^{n}\tilde d_i(T)
\;\le\;(2\sqrt m)^{\,n}\sqrt{\textstyle\prod_{i=1}^{n}(T^\top S T)_{ii}},
\end{equation}
and the right-hand side is minimized over $O(n)$ \emph{exactly} by the frames whose
columns are eigenvectors of $S$---a PCA basis of the discarded block $M$---attaining
$(2\sqrt m)^{\,n}\sqrt{\det S}$ (proof in Appendix~\ref{app:boxvolproof}).
\end{proposition}

Proposition~\ref{prop:boxvol} lifts the matrix-zonotope PCA rule \citep{xie2026} to
polynomial zonotopes. But it is the wrong objective for a network: the box is not the
output---it is transported by the next layer $W$, so the operative quantity is
$\vol\bigl(W\langle 0,B_T\rangle\bigr)$, not $\vol\langle 0,B_T\rangle$. Under that
objective the minimizer is no longer the PCA basis of $M$ but the
\emph{operator-aligned} frame $T{=}V$, where $W{=}U\Sigma V^\top$, which is provably
tight one layer ahead in every output direction.

\begin{theorem}[Per-direction tightness]\label{thm:main}
Let $W=U\Sigma V^\top$ be the next linear layer, with $r$-th singular value
$\sigma_r$ and corresponding left and right singular vectors $u_r=U_{(\cdot,r)}$
and $v_r=V_{(\cdot,r)}$; let $m_j=M_{(\cdot,j)}$ be the $j$-th generator of the
discarded block $M$ \eqref{eq:M}; and let $h_{\mathrm{op}}(\ell)$ and
$h_{\mathrm{std}}(\ell)$ denote the support half-width, in an output direction
$\ell$, of the residual box transported through $W$ when $M$ is boxed in the
operator-aligned frame $T=V$ and in the canonical frame $T=I$, respectively.
Then, for every output left-singular direction $u_r$,
\[
h_{\mathrm{op}}(u_r){=}\sigma_r\!\sum_{j}\bigl\lvert v_r^\top m_j\bigr\rvert
\le
\sigma_r\!\sum_{k,j}\lvert V_{(k,r)}\rvert\,\lvert M_{(k,j)}\rvert
{=}h_{\mathrm{std}}(u_r),
\]
with equality iff the signed terms $V_{(k,r)}M_{(k,j)}$ do not cancel within each
$m_j$. Every output quantity monotone in these widths therefore improves at once, and
the $U$-frame box-hull volume ratio is $\le 1$ with $\lvert\det W\rvert$ cancelling,
so only the
\emph{orientation} $V$ matters (proof in Appendix~\ref{app:thmproof}).
\end{theorem}

But such a fixed, single-layer choice is fragile---blind to activation
curvature, net-negative on $\tanh$, and prone to a depth-compounding blow-up that can
turn a verifiable MNIST query unverifiable; we give the full analysis in
Appendix~\ref{sec:limits}. This motivates keeping the frame \emph{free} but choosing
it \emph{adaptively} and safely---which is \WM{}.

\section{\textsc{WrapMin}: Adaptive Wrapping Minimization}\label{sec:wrapmin}
The idea is simple: at each reduction, take the discarded block that standard
reduction would box anyway, measure the wrapping a handful of candidate frames
would \emph{actually} cause after the next layer, and keep the best---falling back
to the axis-aligned box whenever no rotation helps. This drops the two commitments
that make a fixed frame fragile: a single-layer linear surrogate, and one frame
forced on every reduction. Algorithm~\ref{alg:wrapmin} summarizes the procedure.

\paragraph{The wrapping objective.}
Boxing the discarded block $M$ in frame $T$ and transporting it through the next
operator $W$ produces, in the next pre-activation (neuron) coordinates, a box with
half-widths
\begin{equation}\label{eq:rT}
r(T)\;=\;\lvert W T\rvert\,\bigl(\lvert T^\top M\rvert\,\one\bigr)\;\in\;\R_{\ge0}^{p},
\end{equation}
where $\lvert\cdot\rvert$ is entrywise and $\one$ the all-ones vector (so
$\lvert T^\top M\rvert\one=\tilde d$ are the local half-widths
\eqref{eq:Bpc}). The irreducible part is $\lvert WM\rvert\one$, and by the triangle
inequality $r(T)\ge\lvert WM\rvert\one$ componentwise; the excess
\begin{equation}\label{eq:eW}
e(T)\;=\;r(T)-\lvert WM\rvert\,\one\;\ge\;0
\end{equation}
is exactly the wrapping that reduction injects, in the directions a downstream
verifier reads. \WM{} minimizes the resulting output box (in log-volume form,
which is scale-robust and reduces to the per-direction widths of
Theorem~\ref{thm:main}):
\begin{equation}\label{eq:obj}
\boxed{\;
J(T)\;=\;\sum_{i=1}^{p}\log\!\bigl(\varepsilon+r_i(T)\bigr).
\;}
\end{equation}
Here $\varepsilon=10^{-12}$ (fixed throughout) merely guards the logarithm.

\paragraph{Candidate frames and the identity safeguard.}
Minimizing \eqref{eq:obj} over all of $O(n)$ is a non-convex manifold problem; we
instead evaluate it on a small, well-motivated candidate set
\begin{equation}\label{eq:cands}
\mathcal C=\bigl\{\,I,\;\; V,\;\; U_M,\;\; \widehat T\,\bigr\},
\end{equation}
where $I$ is standard reduction, $V$ is the operator-aligned frame, $U_M$ is the
left singular vectors of $M$ (the shape of the discarded block itself), and
$\widehat T=\operatorname{orth}(W^\top P)$ with $P$ the left singular vectors of
$WM$ (the downstream image of the residual). All four are analytic; data-driven
(sampled point-cloud) frames were never better, since the generators already give
the covariance in closed form. \WM{} returns
$T^\star=\arg\min_{T\in\mathcal C}J(T)$, orthonormal by construction, so
Lemma~\ref{lem:invariance} applies verbatim and reduction stays sound and
budget-preserving. (With no downstream linear map, $V,\widehat T$ are dropped and
$J$ scores the local half-widths; every reduction in a feed-forward network
precedes a linear layer, so this does not arise.) The crucial property is the
safeguard.

\begin{proposition}[Never worse than standard reduction]\label{prop:safe}
Since the identity is a candidate ($I\in\mathcal C$, Eq.~\eqref{eq:cands}) and its
realized width $r(I)=\lvert W\rvert\,(\lvert M\rvert\one)$ \eqref{eq:rT} equals the
post-layer width of standard reduction, the minimizer of the objective
\eqref{eq:obj} satisfies $J(T^\star)\le J(I)$. Hence the output
residual box of \WM{} has log-volume no larger than that of standard reduction at every layer,
and---unlike a fixed frame---can never inflate the enclosure relative to vanilla
under the realized objective.
\end{proposition}

Proposition~\ref{prop:safe} is what stops the depth compounding of
Appendix~\ref{sec:fail3}: where rotating would inflate the realized box, \WM{}
selects $I$ and pays nothing; where the operator-aligned frame helps, it selects
$V$ and inherits Theorem~\ref{thm:main}---a fixed heuristic has no such off-switch.
The scope is per-layer: $J$ scores only the next \emph{linear} layer, so the
multi-layer enclosure is not guaranteed no-worse (the greedy choice could itself
compound with depth), and rare end-to-end regressions do occur at loose budgets.
But the safeguard is tightest where reduction pressure is highest---at the tight
budget \WM{} regresses on only one of the $40$ networks, versus four at the looser
one (Table~\ref{tab:dist}).

\begin{algorithm}[t]
\caption{\WM{}: one order-reduction call}
\label{alg:wrapmin}
\begin{algorithmic}[1]
\REQUIRE $\PZ=\langle c,G,\GI,E\rangle$, budget $K$, sensitivity $S$, next layer $W$
\ENSURE reduced $\PZ'\supseteq$ input set, same budget and order
\STATE score the columns of $[\,G\ \ \GI\,]$ by $\lVert S g\rVert_2$; keep the $K$
  largest, collect the rest in the discarded block $M$ \hfill$\rhd$ Eq.~\eqref{eq:M}
\STATE form the candidate frames $\mathcal C=\{I,\;V,\;U_M,\;\widehat T\}$
  \hfill$\rhd$ Eq.~\eqref{eq:cands}
\FOR{$T\in\mathcal C$}
  \STATE $r(T)\leftarrow\lvert WT\rvert\,\bigl(\lvert T^\top M\rvert\,\one\bigr)$
\STATE $J(T)\leftarrow\sum_i\log\bigl(\varepsilon+r_i(T)\bigr)$
    \hfill$\rhd$ Eqs.~\eqref{eq:rT},~\eqref{eq:obj}
\ENDFOR
\STATE $T^\star\leftarrow\arg\min_{T\in\mathcal C}J(T)$
  \hfill$\rhd$ $I\in\mathcal C$: never worse (Prop.~\ref{prop:safe})
\STATE $\tilde d\leftarrow\lvert T^{\star\top}M\rvert\,\one$; \quad
  $B_{T^\star}\leftarrow T^\star\diag(\tilde d)$
  \hfill$\rhd$ sound by Lemma~\ref{lem:invariance}
\RETURN $\PZ'=\bigl\langle c,\;G_{\mathrm{keep}},\;
  [\,G_{I,\mathrm{keep}}\ \ B_{T^\star}\,],\;E_{\mathrm{keep}}\bigr\rangle$
\end{algorithmic}
\end{algorithm}

\paragraph{Algorithm and cost.}
Algorithm~\ref{alg:wrapmin} summarizes the procedure; it is a drop-in replacement
for the reduction step. The discarded block $M$ is
obtained once by the standard rule \eqref{eq:M}; forming each candidate costs one
thin SVD or QR ($O(n^2 p)$), and scoring it one matrix product---a fixed cost per
reduction, independent of verification difficulty. Measured end to end
(i9-10900K, medians of five runs), this overhead is below noise on narrow layers
(within $\pm2\%$ on ACAS-Xu and VNN-COMP $256{\times}6$; on VertCAS \WM{} is in
fact slightly \emph{faster}, as tighter sets are cheaper to propagate) but
material on wide ones: each reduction on the $200$-wide MNIST sigmoid net adds
${\approx}0.57$\,s, doubling the $3.4$\,s end-to-end time. \WM{} adds no generators
and preserves the approximation order.

\section{Experiments}\label{sec:experiments}
We implement preconditioned reduction as a wrapper around the polynomial-zonotope
neural-network pipeline of CORA \citep{althoff2015,kochdumper2023}, replacing only
the reduction step.\footnote{All code---the reduction wrapper and the scripts
reproducing every experiment---will be released
publicly. Experiments run in MATLAB R2024b with CORA on an Intel
i9-10900K (Ubuntu 24.04, 62\,GB RAM); every random draw (network pool,
perturbation directions, activation fits) uses a fixed seed, so all reported
numbers are deterministic.} All
methods reach the \emph{same} generator budget and approximation order; soundness
is checked in every cell by Monte-Carlo containment and holds throughout. Besides
\emph{standard} reduction we report the \emph{fixed PCA frame}---the current-set
orientation of CORA's stock PCA reduction \citep{althoff2015}, the precursor of
Proposition~\ref{prop:boxvol}---as a zero-cost prior-art baseline, and exponent
relaxation \citep{ladner2024} as an external one (Section~\ref{sec:analysis}).

\begin{figure}[t]
\centering
\includegraphics[width=0.85\columnwidth]{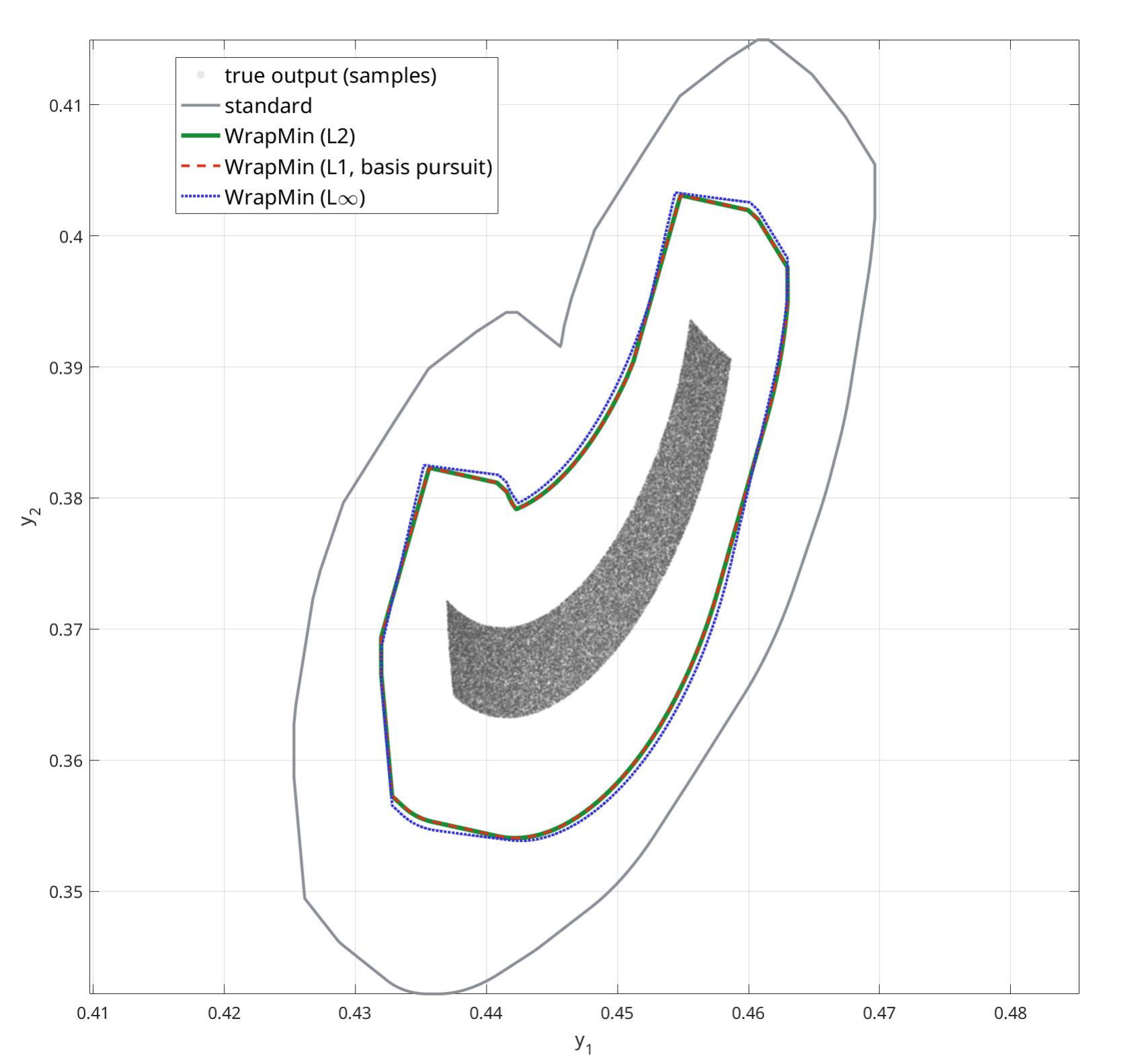}
\caption{\textbf{\WM{} produces tighter output enclosures.}
A curved polynomial zonotope is propagated through a network at a fixed
order-reduction budget; the \WM{} enclosure is \textbf{$58\%$ smaller in
area} than standard Girard reduction (gray), against the true output set (gray
sampled points). Curves show three reduction-selection norms---L2 (green),
$\ell_1$/basis pursuit (red dashed), $\ell_\infty$ (blue dotted): L2 and basis
pursuit coincide and both slightly beat $\ell_\infty$, so we use L2 throughout
(Appendix~\ref{app:bp}).}
\label{fig:nonconvex}
\end{figure}

\subsection{Tighter enclosures across random networks}\label{sec:random}
We draw $40$ random untrained networks (weights and biases i.i.d.\ uniform on
$[-2,2]$; depth $2$--$4$, width $4$--$12$; sigmoid, $\tanh$, or ReLU) and report
the distribution of per-network output-volume improvement over standard reduction,
where \emph{output volume} is the volume of the output-set zonotope enclosure and
the budget $G$ is the number of generators each reduction retains
(Table~\ref{tab:dist}). \WM{} wins on $95\%$ of networks at the tight budget
(median $+57.7\%$) and $90\%$ at the looser one ($+31.1\%$), regressing on at most
a few nets (one-sided sign test $p<10^{-7}$ at both budgets)---consistent with the
per-layer scope of Proposition~\ref{prop:safe}. By
activation (at $G{=}30$) it is uniformly strong on ReLU and sigmoid ($100\%$ win,
median $+49.9\%$ and $+45.7\%$) and break-even on the hard $\tanh$ case ($64\%$ win,
$+0.5\%$), where any reduction-time frame is limited by the activation's curvature.
The \emph{fixed PCA frame} is net-negative on the same pool ($-3.3\%$/$-8.4\%$
median): the free orientation pays off only when it is chosen with the downstream
operator in view.

\begin{table}[t]
\centering\small
\caption{Output-volume improvement over standard reduction across $40$
random networks (positive $=$ tighter; \#worse counts regressions).}
\label{tab:dist}
\setlength{\tabcolsep}{4pt}
\begin{tabular}{llrrr}
\toprule
budget & method & win\% & median & \#worse\\
\midrule
\multirow{3}{*}{$G{=}10$}
 & standard (ref) & ---  & $0.0\%$ & $0/40$\\
 & fixed PCA frame & $45$ & $\bad{-3.3\%}$ & $22/40$\\
 & \WM{} (ours)   & $\mathbf{95}$ & $\good{\mathbf{+57.7\%}}$ & $\mathbf{1/40}$\\
\midrule
\multirow{3}{*}{$G{=}30$}
 & standard (ref) & ---  & $0.0\%$ & $0/40$\\
 & fixed PCA frame & $25$ & $\bad{-8.4\%}$ & $30/40$\\
 & \WM{} (ours)   & $\mathbf{90}$ & $\good{\mathbf{+31.1\%}}$ & $\mathbf{4/40}$\\
\bottomrule
\end{tabular}
\end{table}

Scaling to larger networks (Table~\ref{tab:scale}; depth $3$--$5$, width
$14$--$34$, order $3$), the gains of \WM{} grow with order and reduction pressure
(a cross-pool trend, since the order-$3$ pool also uses larger networks): it wins
on \emph{all} $16$ nets at both budgets (median $+38.9\%$, $+17.7\%$) with zero
regressions, while the fixed PCA frame degrades further (median $-17\%$, worse than
standard on $15$--$16$ of $16$).

\begin{table}[t]
\centering\small
\caption{Larger networks at order $3$ ($16$ nets): improvement over standard
(win\% / median; \#worse).}
\label{tab:scale}
\begin{tabular}{llrr}
\toprule
budget & method & win\% / median & \#worse\\
\midrule
\multirow{3}{*}{$G{=}30$}
 & standard (ref) & --- / $0.0\%$ & $0/16$\\
 & fixed PCA frame & $6$ / $\bad{-17.3\%}$ & $15/16$\\
 & \WM{} (ours)   & $\good{\mathbf{100}}$ / $\good{\mathbf{+38.9\%}}$ & $\mathbf{0/16}$\\
\midrule
\multirow{3}{*}{$G{=}60$}
 & standard (ref) & --- / $0.0\%$ & $0/16$\\
 & fixed PCA frame & $0$ / $\bad{-16.7\%}$ & $16/16$\\
 & \WM{} (ours)   & $\good{\mathbf{100}}$ / $\good{\mathbf{+17.7\%}}$ & $\mathbf{0/16}$\\
\bottomrule
\end{tabular}
\end{table}

\subsection{Real networks: MNIST verification}\label{sec:mnist}
On the MNIST sigmoid network shipped with CORA ($784{\to}200^{6}{\to}10$), an
$\ell_\infty$ robustness query along random perturbation directions verifies under
both standard reduction and \WM{}, but \WM{} is tightest: verification gap
$\good{\mathbf{+4.90}}$ vs.\ $+4.46$ for standard, identical at budgets
$30/50/100$. (A fixed \emph{operator-aligned} frame instead blows up
$\sim\!10^{4}\times$ in projected area and fails to verify; Appendix~\ref{sec:limits}.)

\begin{figure*}[t]
\centering
\includegraphics[width=0.9\textwidth]{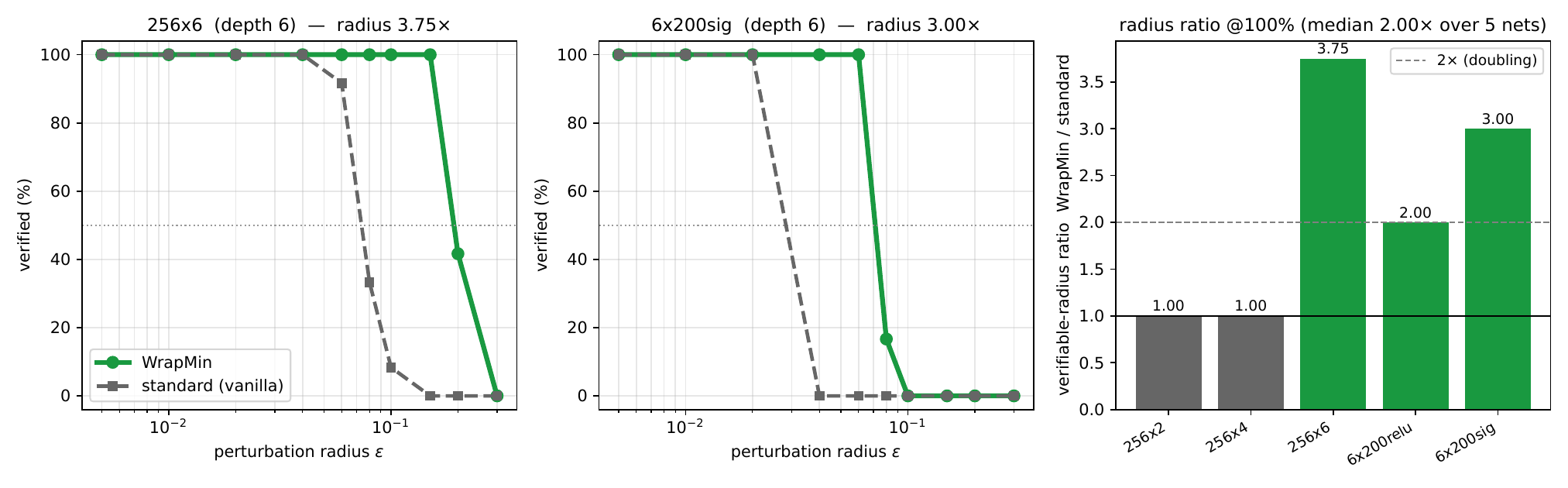}
\caption{\textbf{The verifiable-radius gain lifts from one network to a depth/width
family.} Verification rate vs.\ perturbation radius $\epsilon$ for standard reduction
(gray, dashed) and \WM{} (green) on two representative depth-$6$ networks---VNN-COMP
$256{\times}6$ (ReLU) and $6{\times}200$ (sigmoid)---at $G{=}20$, $12$ instances per
point. Right: per-network ratio of verifiable radii (\WM{}/standard) over all
five networks. The advantage is monotone in depth---negligible where the wide
nets are too robust for reduction to bind, large at depth $6$---and holds across
both activations.}
\label{fig:rate}
\end{figure*}

A single gap understates the effect, so we sweep the radius $\epsilon$ and measure
the fraction of $12$ instances verified across a \emph{family} of real networks:
VNN-COMP \texttt{mnist-net}-$256{\times}\{2,4,6\}$ \citep{bak2021} plus $6{\times}200$
in both activations (Figure~\ref{fig:rate}). \WM{} roughly \emph{doubles the
verifiable radius} where reduction binds---$2.0$--$3.75\times$ on the three depth-$6$
nets, median $2.0\times$ over all five---and the effect is monotone in depth (absent
at depth $2$--$4$, where the wide nets are robust enough that reduction never decides
the query) and holds for both activations.

These are controlled random directions. On the harder full $784$-pixel
$\ell_\infty$ box around $15$ real images \citep{bak2021} the binding reduction
shifts to the \emph{first} layer, so the trend reverses: \WM{} doubles the radius
on the shallow $256{\times}2$ ($2.04\times$) and improves $256{\times}4$
($1.23\times$), but at $256{\times}6$ the order-$2$ enclosure diverges for
\emph{both} methods (Appendix Fig.~\ref{fig:realbox})---verifying \emph{deep} real
networks under full-image perturbations is out of reach for all
polynomial-zonotope propagation, not just \WM{}.

\subsection{Beyond classification: VertCAS and closed loop}\label{sec:beyond}
On the nine VertCAS collision-avoidance networks \citep{julian2019,katz2017}
($3{\to}[20{\times}5]{\to}9$ ReLU), propagating a normalized input box, \WM{} is
tighter than standard on every metric---$0.79\times$ the summed interval width and
$0.12\times$ the box volume, an $8.5\times$ volume reduction (Table~\ref{tab:vertcas}).

\begin{figure}[t]
\centering
\includegraphics[width=0.95\columnwidth]{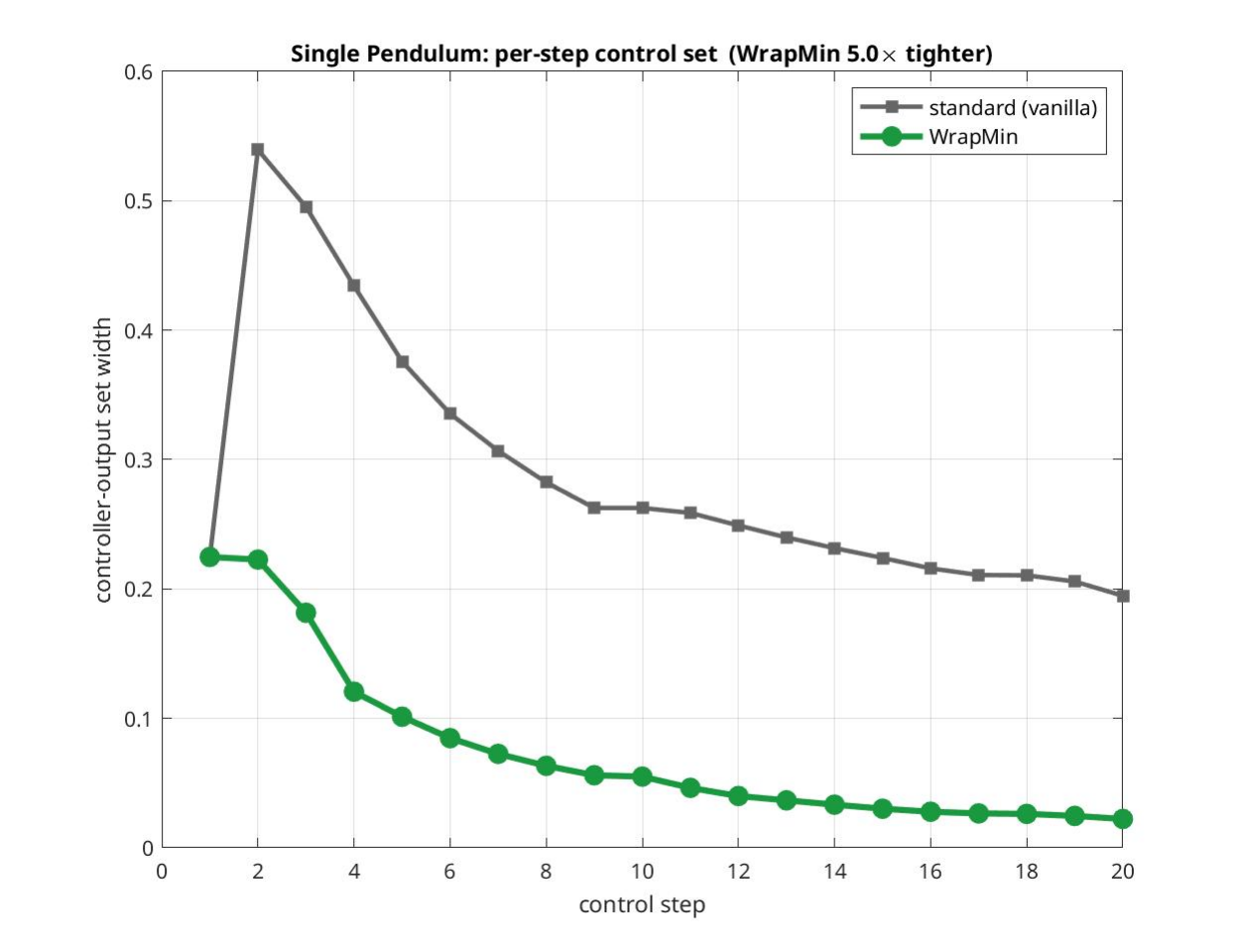}
\caption{\textbf{Closed-loop neural control (single inverted pendulum, ARCH-COMP AINNCS).}
Controller-output set width at each of the $20$ control steps: after the first
step \WM{} (green) is $2.5$--$9\times$ tighter than standard reduction (gray),
about $5\times$ on average.}
\label{fig:closedloop}
\end{figure}

Closed loop is where a single set passes through controller and plant for many
steps and reduction error compounds over the horizon. Running \WM{} inside CORA's
neural-network-controlled reachability on the ARCH-COMP single inverted pendulum
\citep{ivanov2021} ($[2,25,25,1]$ ReLU controller, period $0.05$\,s) shrinks the
controller-output set at every step after the first---${\sim}2.5\times$ at step $2$
up to ${\sim}9\times$ at step $20$, about $5\times$ on average
(Figure~\ref{fig:closedloop})---a stable plateau across the budgets for which
reduction binds, returning to parity once the budget exceeds the controller's
generator count.

\begin{table}[t]
\centering\small
\caption{VertCAS family (nine real networks): output-enclosure size relative to
standard reduction (geometric mean, $G{=}50$; ${<}1$ is tighter). \WM{} improves on
standard on every metric.}
\label{tab:vertcas}
\begin{tabular}{lrrr}
\toprule
method & $\Sigma$ width & box volume & support \\
\midrule
standard      & $1.000$ & $1.000$ & $1.000$\\
\WM{} (ours)  & $\mathbf{0.787}$ & $\mathbf{0.117}$ & $\mathbf{0.785}$\\
\bottomrule
\end{tabular}
\end{table}

\subsection{Composability and a metric caveat}\label{sec:analysis}
On a curved input reach set propagated through an order-$3$ network, \WM{} gives
the tightest output enclosure---$58\%$ smaller in area than standard reduction
(Figure~\ref{fig:nonconvex})---a single-example view of the median gains of
Section~\ref{sec:random}.

\paragraph{Exponent relaxation.}
The one published technique attacking reduction from a different angle
\citep{ladner2024} simplifies the \emph{dependent} part rather than reorienting the
residual (soundness holds in all $448$ cells). As a baseline \WM{} dominates it
(relaxation alone is neutral, median ${\approx}0\%$); as a complement the two stack
soundly, but the increment over \WM{} is small and can be \emph{negative} ($-24\%$
on ReLU), so we recommend it only on smooth activations
(Appendix~\ref{app:exprelax}).

\paragraph{A metric caveat.}
The benefit is \emph{invisible} to canonical-coordinate metrics: between layers
the rotated residual box is wider in canonical axes, so intermediate interval
widths can look worse even when the post-affine output is tighter (App.~A.6). Only
post-affine metrics---output interval, projected volume, specification
support---faithfully reflect preconditioning.

\section{Related Work}
Polynomial zonotopes were introduced for nonlinear reachability
\citep{kochdumper2021,althoff2013} and applied to neural-network verification
\citep{kochdumper2023} with single-set order/abstraction refinement
\citep{ladner2023}. \citet{ladner2024} relax monomial exponents to simplify the
\emph{dependent} part, whereas \WM{} reorients the independent residual; the two
are complementary (Section~\ref{sec:analysis}). Anti-wrapping by preconditioning
originates in the Taylor-model literature---QR and parallelepiped preconditioning,
shrink wrapping \citep{lohner1987,makino2003,bunger2018}---and reached neural
controllers via Verisig\,2.0 \citep{ivanov2021}; we show that transplanting a fixed
linear-part frame to deep order reduction is exactly where it breaks. Orienting an
enclosure by the \emph{current} set is classical---PCA-oriented hulls
\citep{stursberg2003}, zonotope order-reduction studies \citep{kopetzki2017,yang2018},
a PCA reduction in CORA \citep{althoff2015}, and the matrix-zonotope PCA rule
\citep{xie2026} that Proposition~\ref{prop:boxvol} lifts to polynomial
zonotopes---but all are \emph{downstream-unaware}. We instead read the frame off the
next layer, with a per-direction tightness theorem, a failure analysis, and a
wrapping-minimizing replacement. Other verifiers use zonotope/interval abstractions
\citep{singh2018,gehr2018} or branch-and-bound optimization
\citep{xu2020,wang2021,katz2017,bak2021}; Taylor-model frameworks and hybrids target
neural control \citep{huang2019,huang2022,schilling2022}, and star sets offer another
exact representation \citep{tran2020}.

\section{Conclusion}
Order reduction, the accuracy bottleneck of polynomial-zonotope verification,
wastes a free degree of freedom: the frame in which the discarded block is boxed.
Reading it off the next layer's singular vectors gives a clean per-direction
tightness theorem, but that fixed heuristic is fragile and compounds with depth;
\WM{} keeps the frame free but chooses it adaptively to minimize the
\emph{realized} downstream wrapping over candidates that always include the
identity, making it sound, budget-preserving, never worse than standard reduction
under its per-layer objective, and the tightest method across our benchmarks.
More fundamentally, our real-image study (Section~\ref{sec:mnist}) shows the
benefit concentrating on shallow networks while the order-$2$ enclosure diverges
with depth; scaling set-based verification to \emph{deep} networks remains open.

\bibliography{refs}

\appendix
\section{Technical Appendix}\label{app:proofs}
Throughout, $M\in\R^{n\times m}$ is the discarded block \eqref{eq:M},
$d_i=\lVert M_{(i,\cdot)}\rVert_1$ the standard box half-widths \eqref{eq:d}, and
$B_T=T\diag(\tilde d)$ with $\tilde d_i=\lVert(T^\top M)_{(i,\cdot)}\rVert_1$ the
$T$-oriented residual box \eqref{eq:Bpc}. The next layer is $W=U\Sigma V^\top\in\R^{p\times
n}$, $\sigma_1\ge\cdots\ge0$; the operator-aligned frame is $T=V$.

\begin{figure}[t]
\centering
\begin{tikzpicture}[font=\scriptsize, line join=round]
\begin{scope}
  \foreach \x/\y in {-1.05/-0.60, -0.85/-0.52, -0.68/-0.30, -0.48/-0.36,
                     -0.28/-0.10, -0.08/-0.06, 0.12/0.10, 0.32/0.16,
                     0.52/0.30, 0.72/0.40, 0.92/0.55, -0.18/0.04,
                     0.02/-0.16, -0.58/-0.22, 0.42/0.20, 0.62/0.24}
    \fill[black!60] (\x,\y) circle (0.9pt);
  \draw[cstd, dashed, thick] (-1.22,-0.80) rectangle (1.10,0.76);
  \node[cstd, anchor=south west, inner sep=1pt] at (-1.22,0.78) {$T{=}I$: axis-aligned, loose};
  \draw[cwm, thick, rotate around={29:(-0.05,-0.02)}]
      (-1.28,-0.26) rectangle (1.18,0.24);
  \node[cwm, anchor=north west, inner sep=1pt] at (-1.22,-0.84) {frame $T$: tight, same budget};
  \node[black!70, inner sep=1pt] at (-0.68,0.42) {$M$};
\end{scope}
\draw[-{Stealth[length=2mm]}, thick] (1.55,0) -- (2.45,0)
    node[midway, above, inner sep=2pt]{$W$}
    node[midway, below, align=center, inner sep=3pt]{next\\[-2pt] layer};
\begin{scope}[shift={(2.75,-0.85)}]
  \draw[->] (0,0) -- (0,1.9) node[anchor=south east, inner sep=1pt]{$J(T)$};
  \draw (0,0) -- (2.65,0);
  \draw[fill=cstd!35, draw=cstd] (0.22,0) rectangle (0.54,1.55);
  \draw[fill=black!12] (0.82,0) rectangle (1.14,0.95);
  \draw[fill=black!12] (1.42,0) rectangle (1.74,1.15);
  \draw[fill=cwm!30, draw=cwm, thick] (2.02,0) rectangle (2.34,0.55);
  \node[below] at (0.38,0) {$I$};
  \node[below] at (0.98,0) {$V$};
  \node[below] at (1.58,0) {$U_M$};
  \node[below] at (2.18,0) {$\widehat T$};
  \node[cstd, above, inner sep=1.5pt] at (0.38,1.55) {std};
  \node[cwm, above, inner sep=1.5pt] at (2.18,0.55) {$T^\star$};
  \node[anchor=south west, align=left] at (0.30,2.02)
      {realized wrapping after $W$,\\[-1pt] per candidate frame};
\end{scope}
\end{tikzpicture}
\caption{\textbf{One \WM{} reduction call, in a picture.} \emph{Left:} reduction
must enclose the discarded block $M$ (dots) in a box that re-enters the set as
new independent generators. The frame of that box is \emph{free}: the axis-aligned
choice ($T{=}I$, gray dashed; standard reduction) and a rotated frame $T$ (green)
discard the same generators, are equally sound, and spend the same budget
(Lemma~\ref{lem:invariance}). \emph{Right:} \WM{} scores each candidate frame
$\mathcal C=\{I,V,U_M,\widehat T\}$ by the wrapping $J(T)$ it \emph{realizes}
after the next layer $W$ \eqref{eq:obj} and keeps the minimizer $T^\star$. Because
the identity is always a candidate, \WM{} is never worse than standard reduction
under this objective (Proposition~\ref{prop:safe}): here $\widehat T$ wins; on a
layer where no rotation helps, $I$ wins and \WM{} reproduces standard reduction
exactly.}
\label{fig:overview}
\end{figure}
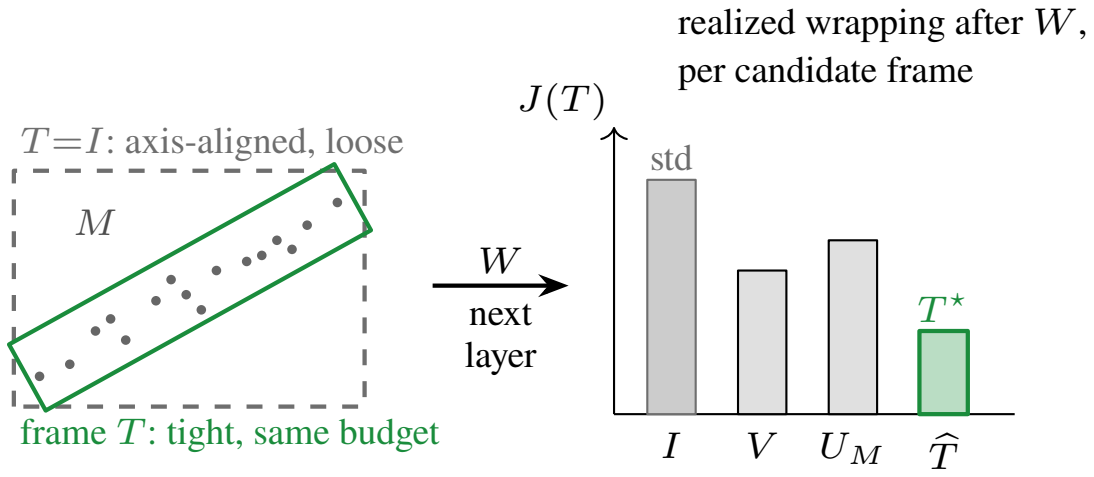

\subsection{Proof of Lemma~\ref{lem:invariance}}
Girard scores a generator $g$ by $\|S\,g\|_2$ after a per-column even-exponent
rescaling $g\mapsto\rho_g g$, $\rho_g\in\{1,\tfrac12\}$. In the $T$-frame the score
is $\|S\,\rho_g\,T^\top g\|_2$; for scalar $S$ (or $S$ applied after the rotation,
as in our implementation) $\|T^\top g\|_2=\|g\|_2$, and $\rho_g$ is unchanged since
$T$ does not touch $E$. Every candidate is scaled identically, the descending order
is preserved, and the discarded block $M$ is identical. Soundness:
$T^\top Z_{\mathrm{rem}}\subseteq\boxhull(T^\top Z_{\mathrm{rem}})=\langle0,
\diag(\tilde d)\rangle$, so
$Z_{\mathrm{rem}}\subseteq T\langle0,\diag(\tilde d)\rangle=\langle0,B_T\rangle$.
Budget: $\diag(\tilde d)$ and $\diag(d)$ each have $n$ columns. \hfill$\square$

\subsection{Proof of Theorem~\ref{thm:main} (incl.\ rectangular $W$)}\label{app:thmproof}
Write $m_j=M_{(\cdot,j)}$, $v_r=V_{(\cdot,r)}$, $u_r=U_{(\cdot,r)}$.
\emph{Operator-aligned residual box.} $WB_V=U\Sigma\diag(\tilde d)$ has column $i$ equal to
$\sigma_i\tilde d_i u_i$ for $i\le\min(p,n)$ and $\mathbf0$ for $i>p$ (discarded
directions in $\ker W$ cost nothing downstream); the nonzero columns are pairwise
orthogonal, so for $r\le p$,
$h_{\mathrm{op}}(u_r)=\sum_i\sigma_i\tilde d_i|u_i^\top u_r|=\sigma_r\tilde d_r
=\sigma_r\sum_j|v_r^\top m_j|=:\sigma_r A_r$.
\emph{Standard residual box.} $WB_I=W\diag(d)$ has columns $d_k w_k$; using
$W^\top u_r=\sigma_r v_r$, $u_r^\top w_k=\sigma_r V_{(k,r)}$, so
$h_{\mathrm{std}}(u_r)=\sigma_r\sum_{k,j}|V_{(k,r)}||M_{(k,j)}|=:\sigma_r B_r$.
\emph{Comparison.} $|v_r^\top m_j|=|\sum_k V_{(k,r)}M_{(k,j)}|\le\sum_k|V_{(k,r)}|
|M_{(k,j)}|$ by the triangle inequality; summing over $j$ gives $A_r\le B_r$.
Equality holds iff the signed terms share one sign per $j$, i.e.\ no
cross-coordinate cancellation. \hfill$\square$

\subsection{Volume identity and magnitude-invariance}
For square invertible $W$, $\vol(WB_T)=2^n|\det W|\prod_i\|(T^\top
M)_{(i,\cdot)}\|_1$ since $|\det T|=1$; the frame enters only through the
row-$\ell_1$ products and $|\det W|$ is common. Comparing through the $U$-frame box
hull, $\vol_U(WB_V)/\vol_U(WB_I)=\prod_r A_r/B_r\le1$, independent of $|\det W|$.
\hfill$\square$

\subsection{Worked $2$-D example}
Let $m=[1,1]^\top$ and $V=\tfrac1{\sqrt2}[\begin{smallmatrix}1&-1\\1&1\end{smallmatrix}]$
($v_1\propto[1,1]$). Then $A_1=|v_1^\top m|=\sqrt2$, $A_2=|v_2^\top m|=0$, whereas
$B_1=B_2=\sqrt2$. In the $V$-frame the generator is purely axis-$1$, so its box is a
\emph{segment} ($\tilde d_2=0$): zero wrapping. The axis-aligned box of $[1,1]^\top$
is the full square, which $W$ shears; the box-hull ratio is $0/2=0$.

\subsection{Only $T=V$ carries the guarantee}
\begin{proposition}\label{prop:unique}
$WB_T$ has pairwise-orthogonal generators for all $\tilde d>0$ iff $WT$ has
orthogonal columns, which---when the nonzero $\sigma_i$ are distinct---holds iff
$T=VP$ for a signed permutation $P$.
\end{proposition}
\begin{proof}
$WB_T=WT\diag(\tilde d)$; column scaling preserves orthogonality, so the condition
is $(WT)^\top(WT)=Q^\top\diag(\sigma_i^2)Q$ diagonal with $Q=V^\top T\in O(n)$. With
distinct $\sigma_i^2$ a real orthogonal $Q$ diagonalizes $\diag(\sigma_i^2)$ only by
signed permutation, so $T=VP$. A frame independent of $W$ (e.g.\ the $U'$ of PCA) gives
$V^\top U'$ generically not a signed permutation, so the bound does not apply.
\end{proof}

\subsection{Canonical-frame inflation}
The half-width of $B_V=V\diag(\tilde d)$ along canonical axis $e_r$ is
$h_{B_V}(e_r)=\sum_i|V_{(r,i)}|\tilde d_i$, which can exceed $d_r$ (rotating a box
enlarges its canonical hull). Thus pre-affine, canonical-coordinate widths can
favor standard reduction even though Theorem~\ref{thm:main} shows the
operator-aligned frame is no worse---and typically strictly better---in every
output left-singular direction \emph{after} $W$. This canonical inflation is precisely the per-layer
cost that compounds with depth (Appendix~\ref{sec:fail3}) and that the identity
safeguard of \WM{} (Proposition~\ref{prop:safe}) caps. \hfill$\square$

\subsection{Why the Operator-Aligned Heuristic Is Fragile}\label{sec:limits}

\subsubsection{The operator-aligned frame}\label{sec:nextw}
Reduction occurs at the output of a nonlinear layer, immediately before the next
linear layer $W=W_{k+1}=U\Sigma V^\top$, which transports the residual box by the
exact map \eqref{eq:affine}; the relevant size is therefore that of $WB_T$ in the
output rather than that of $B_T$ in the current frame. The \emph{operator-aligned}
frame takes $T=V$, for which the transported residual box is axis-aligned in the orthonormal
$U$ basis ($WB_V=U\diag(\sigma_i\tilde d_i)$), whereas standard reduction gives
$W\diag(d)$, whose generators $W$ shears into a fat parallelepiped. Measuring the
contribution of the transported residual box in a direction $\ell$ by the support half-width
$h(\ell)=\sum_g\lvert\ell^\top g\rvert$ gives the per-direction guarantee stated as
Theorem~\ref{thm:main} in the main text (proved in Appendix~\ref{app:thmproof}).
The slack is the cross-coordinate sign cancellation that axis-aligned boxing
destroys. By the same identity, PCA of the current generators optimizes the
irrelevant shape of $Z_{\mathrm{rem}}$, and only $T=V$ orthogonalizes $WB_T$
(App.~A.5); empirically the fixed PCA frame is net-negative on the random pools
(median $-3.3\%$ to $-17.3\%$; Tables~\ref{tab:dist} and~\ref{tab:scale}).

\subsubsection{Why a fixed single-layer frame fails}\label{sec:fail2}
The guarantee concerns a single linear layer and says nothing about the rest of the
network. In canonical per-neuron coordinates the rotated residual box is \emph{wider} than
the axis-aligned one (App.~A.6), and the next activation keys off exactly these
widths. The extra width costs an order-$r$ Taylor remainder that scales with the
curvature of the activation; because $\lvert\tanh'''\rvert=2$ but
$\lvert\mathrm{sig}'''\rvert\le 1/8$, the operator-aligned frame is
\emph{net-negative} on $\tanh$, tightening $100\%$ of the sigmoid and ReLU networks
but only $31\%$ of the $\tanh$ networks (median area \emph{inflation} of
$3.5\%$). A frame chosen to
diagonalize the next linear layer cannot see the curvature of the activation that
follows it.

\begin{figure}[t]
\centering
\includegraphics[width=0.95\columnwidth]{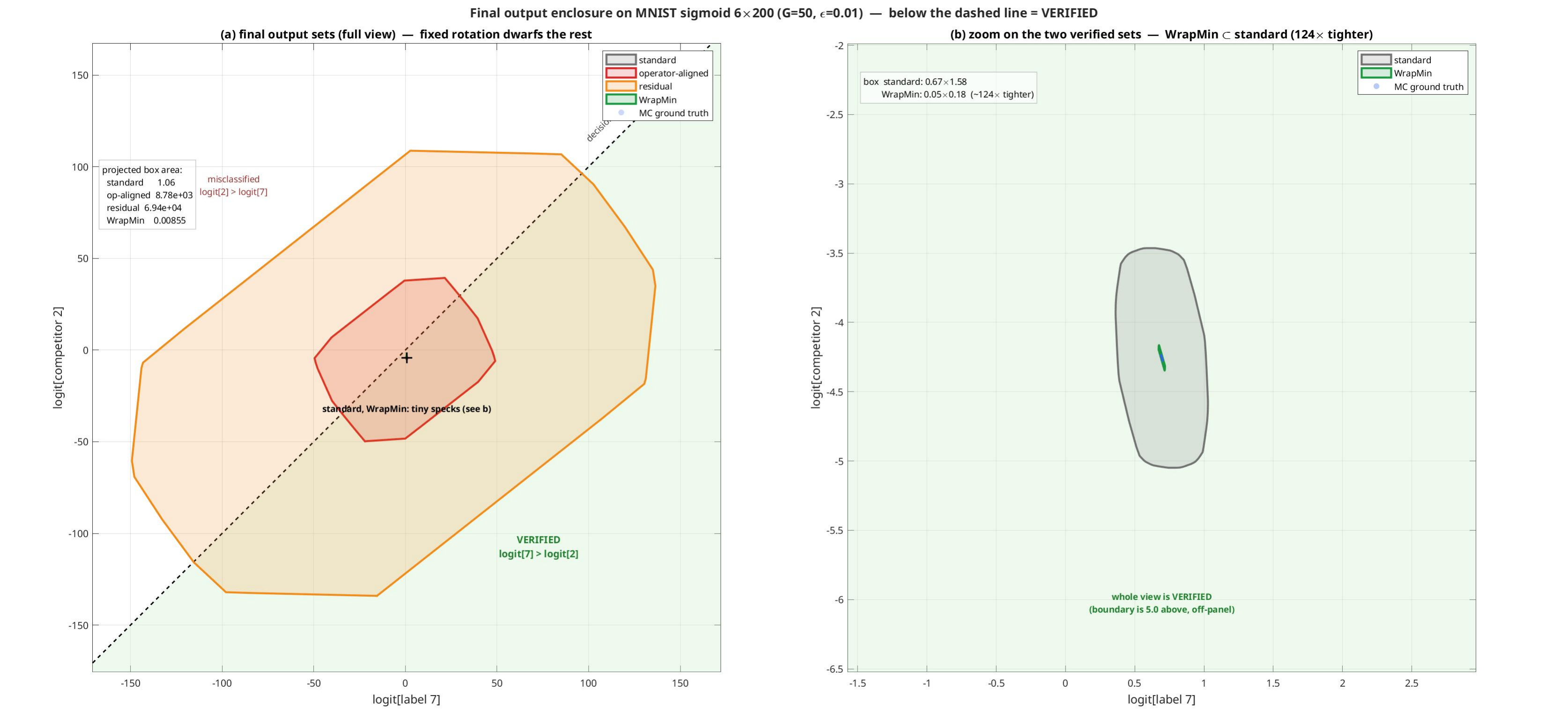}
\caption{Final output enclosure on a real $784{\to}200^{6}{\to}10$ sigmoid network,
projected onto the predicted class ($7$) versus its strongest competitor ($2$).
The dashed diagonal is the decision boundary $\mathrm{logit}_7=\mathrm{logit}_2$;
the green half-plane is the verified region. \textbf{(a)} The operator-aligned
(red) and residual (orange) enclosures are roughly two orders of magnitude larger
per side ($\sim\!10^{4}\times$ in projected area)
and \emph{cross} the boundary into the misclassified region---verification fails.
Standard and \WM{} are the tiny marks at the origin. \textbf{(b)} Zoom: \WM{}
(green) is contained in standard (gray) and is $\sim\!120\times$ tighter, both deep
in the verified region. Projected box area: standard $1.06$, operator-aligned
$8.8{\times}10^{3}$, residual $6.9{\times}10^{4}$, \WM{} $8.6{\times}10^{-3}$.}
\label{fig:mnist_output}
\end{figure}

\subsubsection{Compounding at scale}\label{sec:fail3}
This inflation is paid at \emph{every} reduction and compounds with depth: each layer
hands a slightly inflated set to the next activation, whose error then feeds the next
layer. On a real $784{\to}200^{6}{\to}10$ sigmoid network the effect is catastrophic
(Figure~\ref{fig:mnist_output}): the operator-aligned frame inflates the output by a
factor of $\sim\!10^{4}$ in projected area and spills across the decision boundary, so
verification fails, while standard reduction and \WM{} verify. The failure is
systematic: across $20$ perturbation instances and a budget sweep the operator-aligned
frame is \emph{never} verified. The very mechanism that makes it tight one layer ahead
makes it explode six layers ahead, which is what motivates the adaptive, safeguarded
frame of \WM{}.

\subsection{Alternative norms and basis pursuit}\label{app:bp}
The reduction pipeline is L2-based: generators are ranked for discard by squared
length $\sum_i (SG)_i^2$, and every preconditioning frame is derived from an
SVD/eigendecomposition. We probed whether replacing L2 with an $\ell_1$
(\emph{basis pursuit}) criterion helps, in two places---on the crescent example of
Figure~\ref{fig:nonconvex} and on the $40$-network sweep.

\begin{figure}[t]
\centering
\includegraphics[width=\columnwidth]{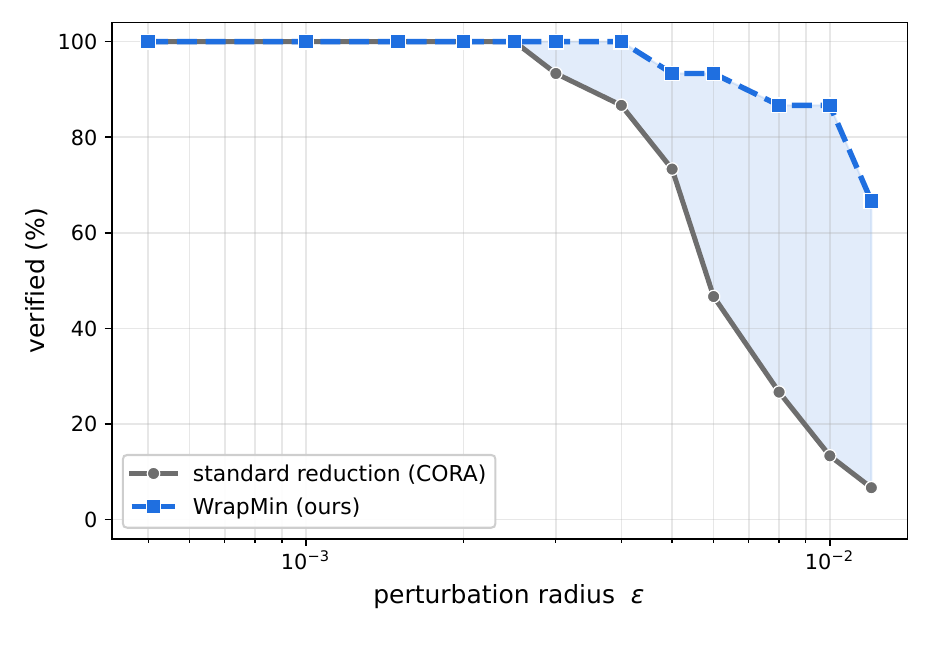}
\caption{\textbf{Real MNIST images, full $784$-pixel $\ell_\infty$ box.} Verification rate
vs.\ perturbation radius $\epsilon$ for standard reduction (gray) and \WM{} (blue) on the
VNN-COMP $256{\times}2$ network ($G{=}20$, $15$ real images): \WM{} roughly doubles the
verifiable radius ($2.04\times$; $+73$ verified points at $\epsilon{=}0.01$). On this
full-box input the gain shrinks with depth ($256{\times}4$: $1.23\times$; see text), unlike
the controlled-direction sweep of Figure~\ref{fig:rate}.}
\label{fig:realbox}
\end{figure}

\begin{figure}[t]
\centering
\includegraphics[width=0.9\columnwidth]{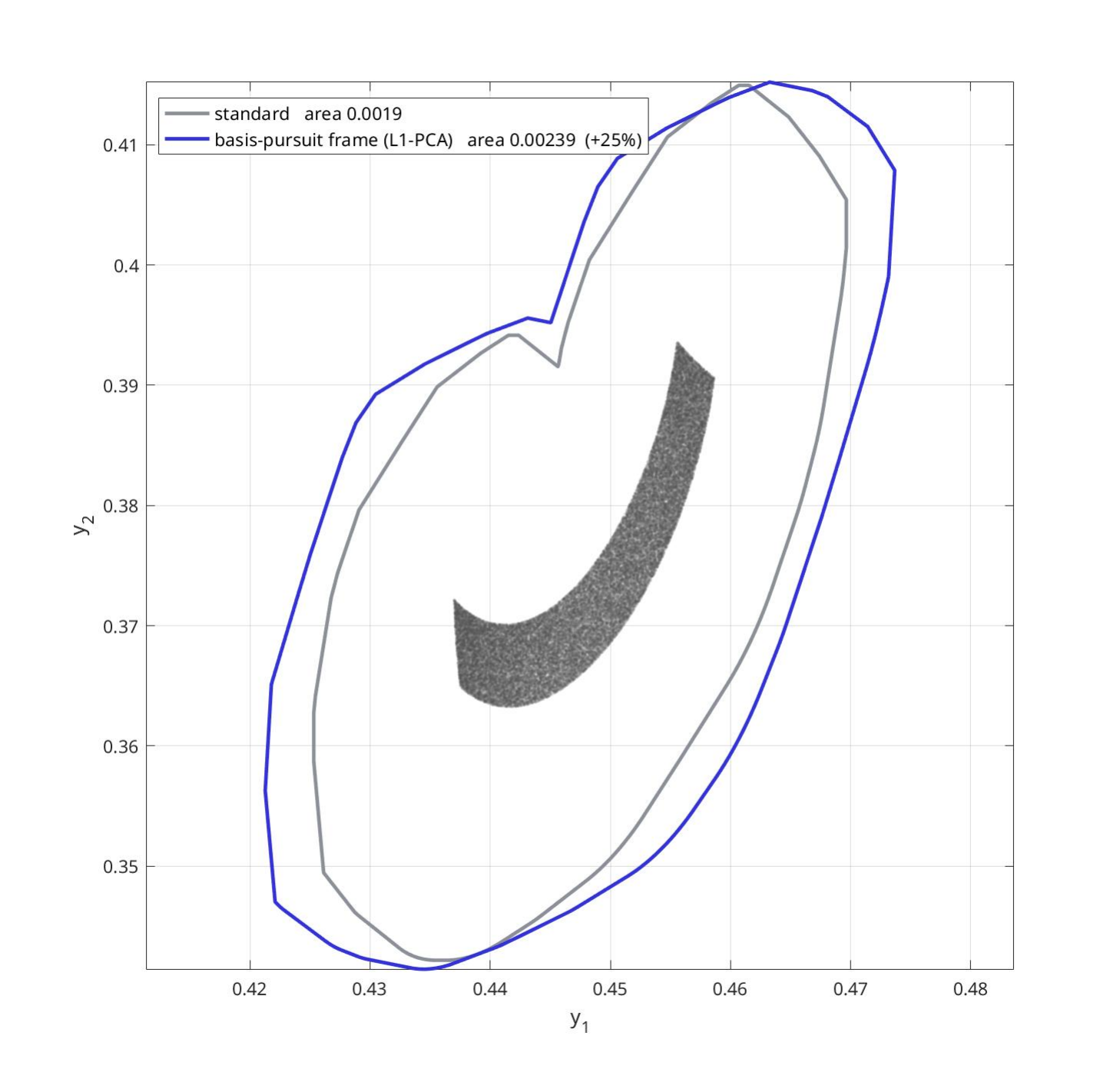}
\caption{\textbf{Basis pursuit as the frame makes it worse.} An $\ell_1$-PCA
(``basis pursuit'') preconditioning frame (blue) inflates the crescent output by
$25\%$ versus standard reduction (gray): a current-set frame is downstream-unaware
regardless of the norm.}
\label{fig:bpframe}
\end{figure}

\paragraph{Basis pursuit as the frame.} Replacing the L2/SVD principal frame with an
$\ell_1$-PCA frame---chosen to maximise the $\ell_1$ dispersion of the generators of the
current set---makes the enclosure \emph{worse}, not better: $+25\%$ area on the
crescent example (Figure~\ref{fig:bpframe}), and across the $40$-network sweep a
median inflation of $9$--$20\%$ at every budget, losing to standard reduction on
$29$--$35$ of $40$ networks (Table~\ref{tab:bpframe}). This is the same failure mode
as current-set PCA preconditioning: a frame read off the \emph{current set}, whatever
the norm, is downstream-unaware. We report it as a negative result---the norm is not
the lever.

\paragraph{Basis pursuit as the selection norm of \WM{}.} Keeping the frame of \WM{} but
replacing its L2 keep/discard criterion with an $\ell_p$ ($p\in\{1,1.5,3,\infty\}$)
criterion barely moves the output. On the crescent the areas are $-57.5\%$ (L2),
$-57.6\%$ ($\ell_1$), and $-55.7\%$ ($\ell_\infty$)---the curves overlap
(Figure~\ref{fig:nonconvex}, panel b). Across the $40$-network sweep
(Table~\ref{tab:norms}) the whole $\ell_p$ family for $p\in[1,3]$ stays within a few
points of $\ell_2$ at every budget, and only $\ell_\infty$ trails---and only at the
binding budget $G{=}20$, where the medians order
$\ell_1{>}\ell_{1.5}{>}\ell_2{>}\ell_3{>}\ell_\infty$ ($+41$ down to $+30\%$). The one
consistent trend is mild and in favour of basis pursuit: $\ell_1$ is never worse than
$\ell_2$ and a little better where reduction binds hardest. We keep $\ell_2$ as the
default since the effect is second-order---the gain of \WM{} comes from the
\emph{frame}, the realised-wrapping selection, not from the ranking norm.

\begin{table}[t]
\centering\small
\caption{\WM{} selection-norm sensitivity on the $40$-network random sweep: median
output-volume improvement over standard reduction (\%, $+$ is tighter) at four
budgets; the win rate is $88$--$98\%$ for every $\ell_p$ row at every budget. The
$\ell_p$ family ($p\in[1,3]$) is within a few points of $\ell_2$ everywhere; only
$\ell_\infty$ trails, and only at the binding budget $G{=}20$. If anything, basis
pursuit ($\ell_1$) is the safest choice---never worse than $\ell_2$, and $+41$ vs
$+37$ at $G{=}20$. We keep $\ell_2$ as the default; the choice is second-order to the
frame.}
\label{tab:norms}
\begin{tabular}{lrrrr}
\toprule
selection norm & $G{=}10$ & $G{=}20$ & $G{=}30$ & $G{=}50$\\
\midrule
$\ell_1$ (basis pursuit) & $+57.7$ & $\mathbf{+41.1}$ & $+31.3$ & $+21.2$\\
$\ell_{1.5}$             & $+57.7$ & $+39.7$ & $+31.1$ & $+21.3$\\
$\ell_2$ (default)       & $+57.7$ & $+37.0$ & $+31.1$ & $+21.0$\\
$\ell_3$                 & $+57.7$ & $+34.0$ & $+31.1$ & $+21.1$\\
$\ell_\infty$            & $+55.9$ & $+29.5$ & $+31.5$ & $+21.1$\\
\bottomrule
\end{tabular}
\end{table}

\begin{table}[t]
\centering\small
\caption{Basis pursuit as the \emph{frame} ($\ell_1$-PCA) vs standard reduction on
the $40$-network sweep: it inflates the enclosure at every budget (median \%
improvement, $+$ is tighter; and the number of networks worse than standard).}
\label{tab:bpframe}
\begin{tabular}{lrrrr}
\toprule
 & $G{=}10$ & $G{=}20$ & $G{=}30$ & $G{=}50$\\
\midrule
median improvement   & $-9.1$ & $-19.7$ & $-10.6$ & $-9.7$\\
\#\,worse (of $40$)  & $29$   & $35$    & $31$    & $34$\\
\bottomrule
\end{tabular}
\end{table}

\subsection{Exponent relaxation: full comparison}\label{app:exprelax}
The exponent relaxation of \citet{ladner2024} merges monomials whose exponents
differ by at most $\eta$, simplifying the \emph{dependent} part so a subsequent
enclosure is cheaper; because it acts on the dependent part while \WM{} reorients
the \emph{independent} residual, it is both an external baseline and a candidate
complement. We evaluate it as both (the \texttt{relaxExponents} routine of CORA,
$\eta{=}1$, applied before reduction); soundness holds in every one of the $448$
sweep cells.

\begin{figure}[t]
\centering
\includegraphics[width=0.85\columnwidth]{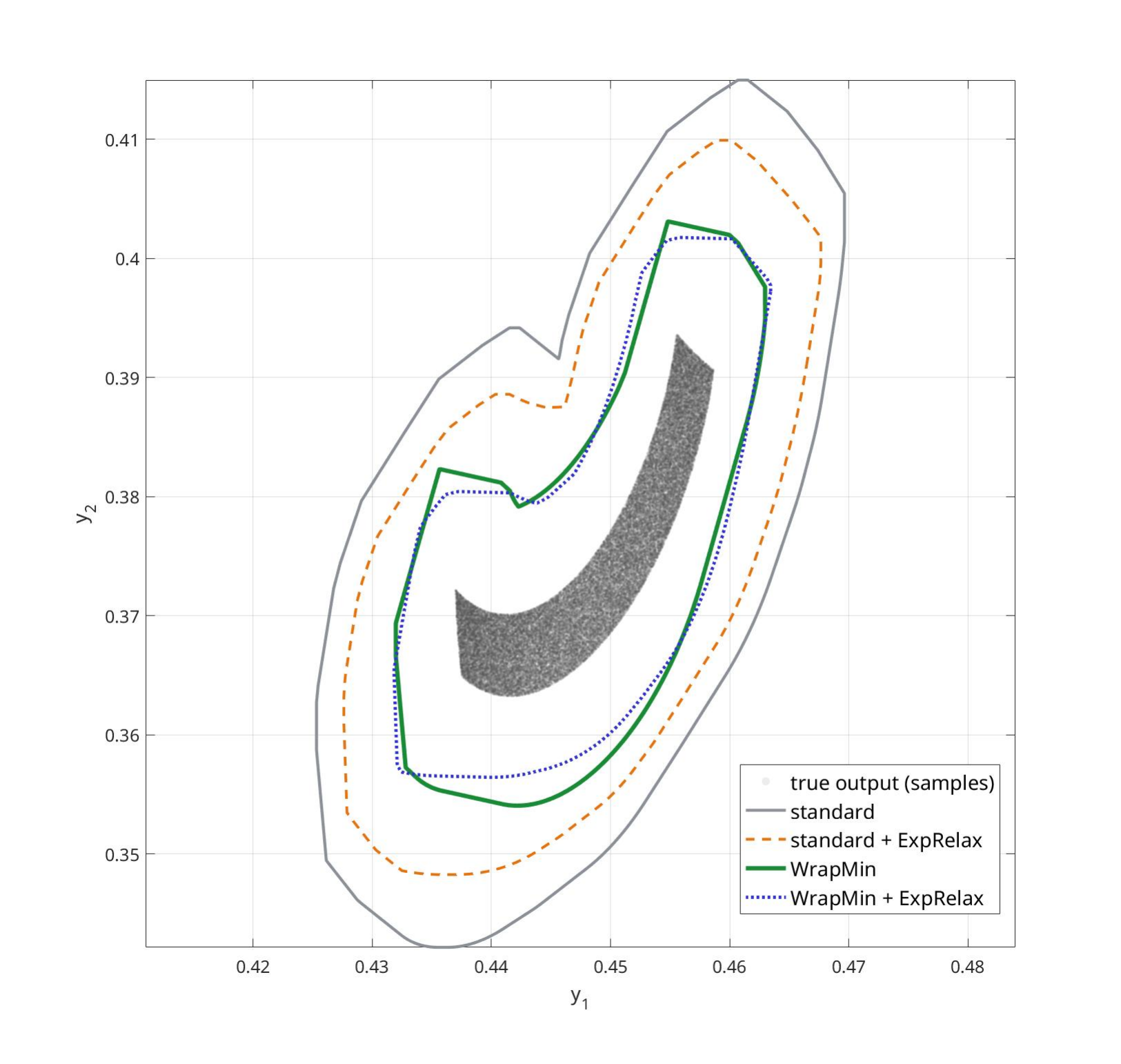}
\caption{\textbf{\WM{} and exponent relaxation are orthogonal and composable.}
Output enclosures on the crescent example of Figure~\ref{fig:nonconvex} for four
combinations; areas relative to standard reduction: standard $0\%$,
standard${+}$ExpRelax $-25\%$, \WM{} $-58\%$, \WM{}${+}$ExpRelax $-59\%$. Exponent
relaxation (acting on the \emph{dependent} part) helps modestly on its own here;
\WM{} (reorienting the \emph{independent} residual) does most of the work; stacking
them is the tightest, but only ${\sim}2$ points beyond \WM{} alone.}
\label{fig:compose}
\end{figure}

\paragraph{As a baseline, \WM{} dominates it.} On the $40$-network volume sweep
(order $2$, Table~\ref{tab:exprelax}) exponent relaxation alone is essentially
neutral: it tightens only \bad{$40$--$42\%$} of networks with a median change of
\bad{$\approx\!0\%$}, and can even inflate the output, since it trades dependent
terms for independent residue with no mechanism to absorb it. \WM{}, by contrast,
tightens $90$--$95\%$ with a median of $+31$ to $+58\%$. The same holds at order
$3$ (depth $3$--$5$, width $14$--$34$): relaxation alone wins $38\%$ (median
$\approx\!0\%$) while \WM{} wins $100\%$ (median $+18$ to $+39\%$). On the MNIST
$6{\times}200$ sigmoid network relaxation leaves the verification gap unchanged
($4.46$, identical to standard), whereas \WM{} improves it to $4.90$. Exponent
relaxation targets \emph{representation complexity}, not the residual wrapping
\WM{} removes, which is why it barely moves these output-tightness metrics.

\paragraph{As a complement, it is safe but marginal.} Because the two methods act
on orthogonal pieces of the representation, stacking them is sound and
budget-preserving, and \WM{}\,$\oplus$\,ExpRelax remains far tighter than vanilla
($80$--$98\%$ win). The \emph{increment} over \WM{} alone, however, is small and
not robustly signed: at order $2$, $G{=}30$ it is $+1.5\%$ on sigmoid, $0.0\%$ on
$\tanh$, and \bad{$-24\%$} on ReLU---whose low-order fit leaves nothing to merge,
so relaxation only injects residue that reduction must re-box---and at order $3$ it
stays within a few percent and changes sign with the budget. On the real MNIST
sigmoid net it matches \WM{} to three digits ($4.90$). The practical takeaway is a
clean positioning rather than a stacked win: \WM{} is the stronger of the two
reduction-time techniques, and exponent relaxation composes with it safely---worth
enabling as an inexpensive add-on on smooth-activation networks, and best left off
on ReLU.

\begin{table}[t]
\centering\small
\caption{Exponent relaxation \citep{ladner2024} as an external baseline.
Per-model output-volume improvement vs.\ standard reduction ($40$ random
networks, order~$2$; positive $=$ tighter). Relaxation alone is neutral; \WM{}
dominates; the stack stays far ahead of vanilla. Soundness held in all cells. The
\emph{increment} of the stack over \WM{} alone is small and
smooth-activation-specific (sigmoid $+1.5\%$, $\tanh$ $0\%$, ReLU $-24\%$ at
$G{=}30$; text).}
\label{tab:exprelax}
\setlength{\tabcolsep}{4.5pt}
\begin{tabular}{lrrrr}
\toprule
& \multicolumn{2}{c}{$G{=}10$} & \multicolumn{2}{c}{$G{=}30$}\\
\cmidrule(lr){2-3}\cmidrule(lr){4-5}
method & win\% & median & win\% & median\\
\midrule
ExpRelax & $40$ & \bad{$-0.0\%$} & $42$ & \bad{$-0.1\%$}\\
\WM{}                       & $95$ & $\mathbf{+57.7\%}$ & $\mathbf{90}$ & $\mathbf{+31.1\%}$\\
\WM{}\,$\oplus$\,ExpRelax   & $\mathbf{98}$ & $+55.8\%$ & $80$ & $+27.2\%$\\
\bottomrule
\end{tabular}
\end{table}

\subsection{Proof of Proposition~\ref{prop:boxvol}}\label{app:boxvolproof}
Since $(T^\top S T)_{ii}=\lVert(T^\top M)_{(i,\cdot)}\rVert_2^2$, Cauchy--Schwarz on
$\R^m$ gives $\tilde d_i=\lVert(T^\top M)_{(i,\cdot)}\rVert_1\le\sqrt m\,
\lVert(T^\top M)_{(i,\cdot)}\rVert_2=\sqrt{m\,(T^\top S T)_{ii}}$, which is
\eqref{eq:boxbound}. Minimizing its right-hand side is minimizing
$\prod_i(T^\top S T)_{ii}$; by Hadamard's inequality $\prod_i Q_{ii}\ge\det Q$ for
$Q\succeq0$ (equality iff $Q$ is diagonal) and $\det(T^\top S T)=\det S$ for
$T\in O(n)$, the minimum is attained iff $T^\top S T$ is diagonal, i.e.\ $T$
diagonalizes $S$. Finally $\langle 0,M\rangle$ is a zonotope regardless of how $M$
splits into dependent and independent generators, so the bound is identical to the
zonotope case and reduction leaves the polynomial-zonotope dependency structure
untouched. \hfill$\square$

\end{document}